\documentclass[conference]{IEEEtran}
\IEEEoverridecommandlockouts
\usepackage{cite}
\usepackage{amsmath,amssymb,amsfonts}
\usepackage{algorithmic}
\usepackage{graphicx}
\usepackage{textcomp}
\usepackage{xcolor}
\usepackage[numbers]{natbib}
\usepackage{booktabs}
\usepackage{multirow}
\usepackage{threeparttable} %
\usepackage{url}
\usepackage{hyperref} 
\usepackage{enumitem}
\usepackage{xcolor}
\usepackage{colortbl}
\usepackage{soul}
\usepackage{eso-pic}

\def\BibTeX{{\rm B\kern-.05em{\sc i\kern-.025em b}\kern-.08em
    T\kern-.1667em\lower.7ex\hbox{E}\kern-.125emX}}

\begin{document}

\title{Drought-Responsive Gene Regulation Prediction in Multi-Variety Rice Using Promoter Motif Counts and Biological Context Embeddings
}

\author{%
\IEEEauthorblockN{Md Saiful Islam Sajol}%
\IEEEauthorblockA{\footnotesize
\textit{Dept. of Computer Science}\\
\textit{Louisiana State University}\\
Baton Rouge, USA\\
msajol1@lsu.edu}
\and
\IEEEauthorblockN{Magesh Rajasekaran\\Supratik Mukhopadhyay}%
\IEEEauthorblockA{\footnotesize
\textit{Dept. of Environmental Sciences}\\
\textit{Center for Computation and Technology}\\
\textit{Louisiana State University}\\
Baton Rouge, USA\\
\{mrajas1, mmukho1\}@lsu.edu}
\and
\IEEEauthorblockN{Chris Alvin}%
\IEEEauthorblockA{\footnotesize
\textit{Dept. of Computer Science}\\
\textit{Furman University}\\
Greenville, USA\\
chris.alvin@furman.edu}
\and
\IEEEauthorblockN{Prasanta K. Subudhi}%
\IEEEauthorblockA{\footnotesize
\textit{School of Plant, Environmental and Soil Sciences}\\
\textit{Louisiana State University Agricultural Center}\\
Baton Rouge, USA\\
PSubudhi@agcenter.lsu.edu}
}

\maketitle
\AddToShipoutPictureBG*{%
\AtPageLowerLeft{%
\put(\LenToUnit{0.5\paperwidth},\LenToUnit{0.35in}){%
\makebox[0pt][c]{\parbox{\textwidth}{\centering\scriptsize
\copyright~2026 IEEE.
Personal use of this material is permitted.
Permission from IEEE must be obtained for all other uses, in any current or future media, including reprinting/republishing this material for advertising or promotional purposes, creating new collective works, for resale or redistribution to servers or lists, or reuse of any copyrighted component of this work in other works.
Accepted to the 2026 IEEE International Conference on Big Data (BigData).}}}}}

\begin{abstract}
We address the binary classification problem of predicting drought-responsive gene regulation direction (up- vs.\ down-regulated) in rice from 1{,}000~bp promoter sequences and biological context metadata.
We use 44{,}502 samples from the RiceMetaSys database consisting of 13 rice varieties, 8 tissue types, and 6 developmental stages.
We engineer an 85-dimensional feature vector combining counts of 54 known cis-regulatory motifs, four compositional sequence statistics, and one-hot-encoded biological context.
We propose \texttt{GatedFusion}, a bidirectional LSTM with a learned sigmoid gate that dynamically weights motif representations against biological context embeddings, and evaluate it against six baseline architectures.
A custom \texttt{HierarchicalFocalLoss} addresses simultaneous class and condition imbalance arising from the highly skewed variety distribution.
\texttt{GatedFusion} achieves the best Matthews Correlation Coefficient (MCC~$=$~0.4213), ROC-AUC~$=$~0.7815 and PR-AUC~$=$~0.8029, with Precision (0.7335) on the held-out test set.  
A top-$k$ variety selection analysis identifies all 13 varieties as the optimal training configuration (AUC~$=$~0.7958).
A controlled context-sensitivity experiment on 551 test promoters appearing under multiple biological contexts confirms that \texttt{HybridLSTM} adjusts its predictions correctly when biological context genuinely changes the regulation direction ($\Delta = +31$ percentage points between correct-flip and spurious-flip rates). Source code is available at: \href{https://github.com/MdSaifulIslamSajol/Drought-Responsive-Rice-Gene-Regulation-Prediction}{\textcolor{blue}{ https://github.com/MdSaifulIslamSajol/Drought-Responsive-Rice-Gene-Regulation-Prediction}}.
\end{abstract}


\section{Introduction}
Rice is the primary caloric staple for over half the global population.
Its production is increasingly threatened by droughts that are becoming more frequent under climate change~\cite{sandhu2017RiceMetaSys}.
Under water deficit, rice activates a complex transcriptional response.
Some genes are upregulated, while others are suppressed.
These drought-responsive changes are controlled in part by molecular switches in promoter regions: short DNA patterns known as \emph{cis-regulatory motifs}.
In this study, we focus on motifs located in the ${\sim}1{,}000$~bp promoter region upstream of each gene.
Several motif families have been linked to drought response in rice; these include ABA-Responsive Elements (ABRE), Dehydration-Responsive Elements (DRE/CRT), and MYB transcription factor binding sites.
Each motif family recruits specific regulatory proteins that modulate gene transcription under water stress~\cite{yamaguchi2006}.
Together, these motifs provide a mechanistic link between promoter sequence composition and drought-responsive gene expression.

Whether a gene is activated or suppressed under drought is not determined by its promoter sequence alone.
The biological context in which that gene is expressed, including the rice variety, tissue type, and developmental stage, modulates the outcome significantly.
A gene may be up-regulated in the panicle of one variety yet down-regulated in the root of the same variety, or show the opposite pattern in a genetically distinct variety under identical tissue and stage conditions.
Predicting the regulation direction from promoter sequence and context is thus a context-sensitive binary classification problem with practical value for molecular breeding.

Existing computational tools approach gene regulation primarily through motif detection, identifying which binding sites are present but not predicting the transcriptional consequence~\cite{Zhou2015,Kelley2016}.
We address this gap with the following contributions, evaluated against six baseline architectures.
We propose \texttt{GatedFusion}, a novel architecture that pairs a bidirectional LSTM (BiLSTM)~\cite{BiLSTM} motif encoder with a sigmoid gate that learns how to optimally combine sequence-derived motif signals with embeddings of the biological context.
We introduce \texttt{HierarchicalFocalLoss} that simultaneously corrects for binary class imbalance and the skew in variety, tissue, and stage representation within the training data.
We perform a systematic top-$k$ variety selection analysis to evaluate how increasing diversity in variety in the training set affects predictive performance.
We directly validate the context-conditional design through a controlled experiment that isolates the effect of biological context by holding promoter sequence fixed and varying only variety, tissue, and stage inputs across repeated test observations.
To our knowledge, this is the first application of gated multi-branch fusion to drought regulation prediction in rice and the first systematic evaluation of how training set variety composition governs model performance.

\section{Related Works}
\label{sec:related}

\textbf{Motif-based regulatory analysis.}
Classical bioinformatics tools such as MEME~\cite{Bailey2009} and FIMO~\cite{Grant2011} identify and catalog transcription factor binding sites in promoter regions but produce no prediction of regulatory outcome.
The question of whether a detected motif will drive up- or down-regulation under a specific stress condition remains outside their scope.
More recently, Smet et al.~\cite{Smet2023} trained random forest models on promoter sequence features, including known motifs and enriched oligomers, to anticipate transcriptional reactions to drought and heat stress in rice (\textit{Oryza sativa}).
That work demonstrated that sequence-level features carry meaningful predictive signal for stress-responsive regulation.
However, it evaluated only a single variety and did not incorporate biological context such as rice variety, tissue type, or developmental stage.
Our work extends this foundation by replacing random forest classification with deep hybrid architectures, introducing gated fusion of motif and context representations, and providing the first multi-variety evaluation of this prediction task.

\textbf{Deep learning on plant regulatory sequences.}
Recent work has shown that deep learning can recover regulatory signals  from plant DNA sequences themselves.
PlantBind~\cite{plantbind2022} uses an attention-based multi-label network for predicting plant transcription-factor binding sites from sequence and shape profiles.
Peleke et al.~\cite{Peleke2024} trained interpretable convolutional models on flanking regions from four plant species, exceeding 80\% expression-prediction accuracy and identifying conserved and species-specific regulatory features.
DeepPlantCRE~\cite{deepplantcre2025} extends this line of work with a Transformer-CNN hybrid for cross-species expression modeling from cis-regulatory sequences.
None of these approaches incorporates the biological context of expression measurement: variety, tissue type, and developmental stage are either fixed by design or omitted as model inputs.
This omission is consequential.
In a direct test holding promoter sequence fixed and varying only biological context, we show that the same promoter sequence can drive opposite regulatory predictions depending on variety, tissue, and stage, confirming that context carries predictive signal that sequence alone cannot provide.

\textbf{Rice drought transcriptomics.}
RiceMetaSys~\cite{sandhu2017RiceMetaSys} consolidates drought-responsive expression profiles from many independent rice studies into a single curated resource.
Prior use of this database has been largely descriptive, focusing on identifying differentially expressed gene sets.
Predictive models that estimate regulatory direction from both sequence features and experimental context jointly remain scarce.

\textbf{Gated fusion for multi-modal learning.}
The principle of learning a dynamic weighting between two heterogeneous input streams via a sigmoid gate has proven effective in gated convolutional language models~\cite{dauphin2017} and in a range of multi-modal tasks.
HybridGatedFusion applies this idea to the genomic domain, using the gate to arbitrate between the motif-derived sequence representation and the biological context embedding on a sample-by-sample basis.

\section{Dataset and Data Preparation}
\label{sec:data}

This section describes the RiceMetaSys dataset used in our experiments, the pipeline by which raw promoter sequences and biological metadata are transformed into model-ready feature vectors, and the strategies used to handle the severe class and condition imbalance present in the data.

\begin{table}[!t]
\centering
\caption{Dataset Overview and Train/Dev/Test Split Statistics}
\label{tab:dataset_overview}
\renewcommand{\arraystretch}{1.2}
\begin{tabular}{lcccc}
\hline
\textbf{Split} & \textbf{Samples} & \textbf{Up-reg} & \textbf{Down-reg} & \textbf{\% Up} \\
\hline
Train & 35,601 & 18,972 & 16,629 & 53.3\% \\
Dev   & 4,450  & 2,372  & 2,078  & 53.3\% \\
Test  & 4,451  & 2,372  & 2,079  & 53.3\% \\
\hline
\textbf{Total} & \textbf{44,502} & \textbf{23,716} & \textbf{20,786} & \textbf{53.3\%} \\
\hline
\end{tabular}
\end{table}

\begin{table}[!t]
\centering
\caption{Sample Distribution Across Tissue Types and Growth Stages}
\label{tab:tissue_stage_distribution}
\renewcommand{\arraystretch}{1.2}
\begin{tabular}{lc|lc}
\hline
\textbf{Tissue} & \textbf{Samples} & \textbf{Growth Stage} & \textbf{Samples} \\
\hline
Seedling      & 9,186 & Reproductive     & 25,774 \\
Root          & 9,056 & Vegetative       &  7,052 \\
Panicle       & 8,600 & Seedling         &  5,762 \\
Leaf          & 7,541 & Panicle Elong.   &  2,799 \\
Flag Leaf     & 3,643 & Tillering        &  2,234 \\
Inflorescence & 2,459 & Booting          &    881 \\
Anther        & 2,315 & —                &      — \\
Pistil        & 1,702 & —                &      — \\
\hline
\textbf{Total} & \textbf{44,502} & \textbf{Total} & \textbf{44,502} \\
\hline
\end{tabular}
\end{table}

\subsection{The Data}
Our experiments use the RiceMetaSys database~\cite{sandhu2017RiceMetaSys}, a curated repository of drought-responsive gene expression profiles drawn from numerous published rice studies.
Each sample consists of a 1{,}000~bp promoter DNA sequence paired with metadata recording the rice variety, tissue type, and developmental stage at which expression was measured.
The prediction target is a binary label indicating whether the gene is up-regulated or down-regulated under drought stress.
Promoter sequences were obtained from RAP-DB~\cite{rapdb2013} by aligning RiceMetaSys gene identifiers to RAP-IDs and extracting the corresponding entries from the IRGSP-1.0 upstream FASTA file.
After filtering out records with missing sequences, 44{,}502 usable samples remained.
Table~\ref{tab:dataset_overview} summarizes the train/dev/test split.
Table~\ref{tab:tissue_stage_distribution} shows sample distribution over 8 tissue types, and 6 developmental stages.
The binary labels are moderately balanced (53.3\% up-regulated), but the variety distribution is heavily concentrated (Table~\ref{tab:cross_variety_performance}): IR64 contributes 39.6\% of all samples while Chandan provides only 0.3\%.

\subsection{Data Preparation Pipeline}
\label{sec:pipeline}

\textbf{Motif scanning.}
Each promoter is interrogated for 54 drought-related cis-regulatory motifs\footnote{Full listing available at the project \href{https://github.com/MdSaifulIslamSajol/Drought-Responsive-Rice-Gene-Regulation-Prediction}{repository}.} via regular-expression pattern matching applied independently to the forward strand and its reverse complement.
The motif set spans ABA-responsive elements (ABRE, ABRE\textunderscore{}core, CE1, CE3), dehydration and cold responsive elements (DRE\textunderscore{}CRT, DRE\textunderscore{}full, LTRE), MYB transcription factor binding sites (MYB\textunderscore{}core, MYB1AT, MYBCORE), WRKY binding sites (WBOX), heat shock elements (HSE), and ethylene-responsive elements (GCC\textunderscore{}box, ERE).
It also includes 15 short 4-mer regulatory sequences (ACGT, CACG, GATA, etc.), all drawn from the PLACE~\cite{Higo1998PLACE} and PlantCARE~\cite{Rombauts1999PlantCARE} databases.

\begin{table}[!t]
\centering
\caption{Feature Engineering Summary for Motif-Based Classification}
\label{tab:feature_summary}
\renewcommand{\arraystretch}{1.2}
\begin{tabular}{llc}
\hline
\textbf{Feature Group} & \textbf{Description} & \textbf{Count} \\
\hline
Motif Counts     & Global motif occurrence counts          & 54 \\
Sequence Stats   & Length, GC content, AT content, GC skew & 4  \\
Variety (One-hot) & 13 rice variety categories             & 13 \\
Tissue (One-hot)  & 8 tissue types                         & 8  \\
Stage (One-hot)   & 6 growth stages                        & 6  \\
\hline
\textbf{Total}   & \textbf{All feature groups combined}    & \textbf{85} \\
\hline
\end{tabular}
\end{table}

\textbf{Feature construction.}
Table~\ref{tab:feature_summary} summarizes the five feature groups that form the 85-dimensional input vector.
For each sample we compute: (i)~54 global motif occurrence counts with no positional binning, (ii)~four sequence composition statistics (length, GC content, AT content, GC skew), and (iii)~one-hot encodings of variety (13 dimensions), tissue (8), and stage (6).
WE standardize the resulting vector  utilizing mean and variance calculated on the training partition only.

\textbf{Splits.}
Stratified sampling is used to produce 80/10/10 train/dev/test partitions, holding the class ratio constant in each split (Table~\ref{tab:dataset_overview}).

\textbf{Class and condition imbalance.}
Imbalance is handled through a custom loss function rather than resampling (Section~\ref{sec:loss}).

\section{Model Architectures}

\begin{figure}[t!]
    \centering
    \includegraphics[width=0.50\textwidth]{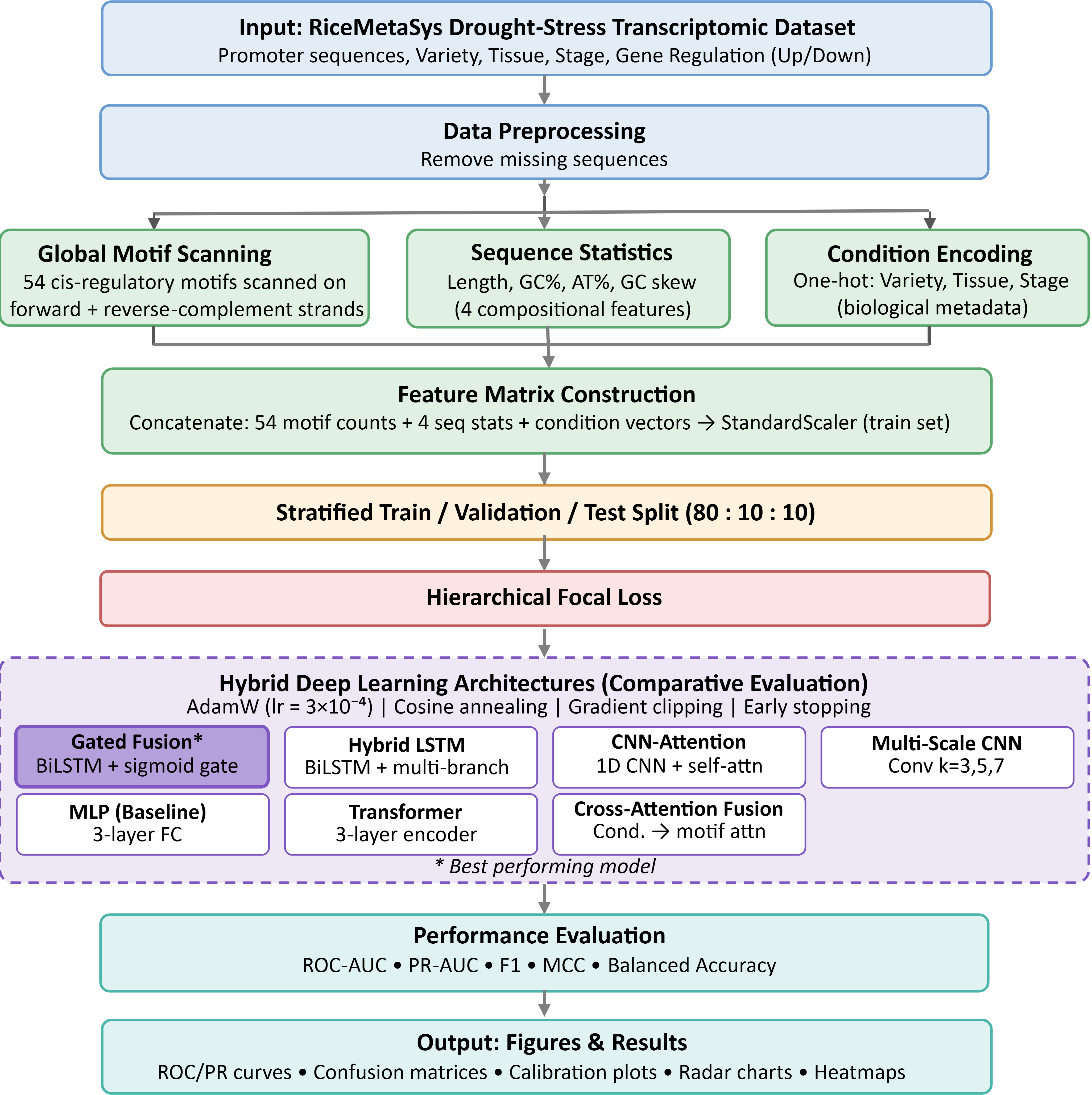}
    \caption{Pipeline overview for motif-based prediction of drought-responsive gene regulation in rice.
    Promoter sequences and biological metadata are processed through five stages: data preparation, feature engineering (motif counting, sequence statistics, and context encoding), stratified splitting, training of seven hybrid architectures under \texttt{HierarchicalFocalLoss}, and comprehensive evaluation against held-out test metrics.}  
    \label{fig:flowchart}
\end{figure}

Fig.~\ref{fig:flowchart} illustrates the full modeling pipeline.
All seven architectures operate on the same 85-dimensional input, divided into a motif block (54 counts), a sequence statistics block (4 values), and three one-hot context blocks encoding variety, tissue, and stage.
Each model routes these blocks through dedicated processing branches before a shared fusion stage with Batch Normalization and dropout ($p = 0.4$).
Training is governed by \texttt{HierarchicalFocalLoss} (Section~\ref{sec:loss}), which simultaneously corrects for class and condition imbalance during optimization.
The evaluation stage reports six performance metrics on the held-out test set, supplemented by per-variety breakdowns and the top-$k$ variety selection analysis described in Section~\ref{sec:methodology}.

We first describe six baseline architectures that establish points of comparison along the same input structure, then introduce \texttt{GatedFusion} as a variation that adds learned gating to the fusion step.

\subsection{Baseline Architectures}
\label{sec:baselines}

Six architectures share the motif encoder block, context encoder, and fusion-layer structure described above, differing only in how the motif block is processed.
\textbf{HybridLSTM} uses a 2-layer bidirectional LSTM motif encoder~\cite{BiLSTM,schuster1997bidirectional} and fuses the resulting motif and context representations via direct concatenation.
\textbf{HybridCNNAttention} substitutes three 1D convolutional layers and a self-attention head~\cite{vaswani2017,lecun1998} for the LSTM, extracting local motif patterns before global re-weighting.
\textbf{HybridMultiScaleCNN} uses parallel convolutional filters at kernel sizes $k \in \{3,5,7\}$, concatenating their outputs to represent motif interactions at three spatial scales.
\textbf{HybridMLP} replaces the sequential motif encoder with a three-layer feedforward network, making no structural assumptions about relationships among motifs.
\textbf{CrossAttentionFusion} allows the motif and context representations to mutually attend to one another before fusion, enabling richer cross-stream interaction.
\textbf{HybridTransformer} represents each motif count as an input token and adds learned variety, tissue, and stage embeddings as leading prefix tokens so that self-attention can directly relate biological context to every motif.
The full sequence is then encoded with a 3-layer Transformer~\cite{vaswani2017}.

\subsection{\texttt{GatedFusion}: Proposed Architecture}
\label{sec:gated-fusion}

\begin{figure}[t!]
    \centering
    \includegraphics[width=0.9\columnwidth]{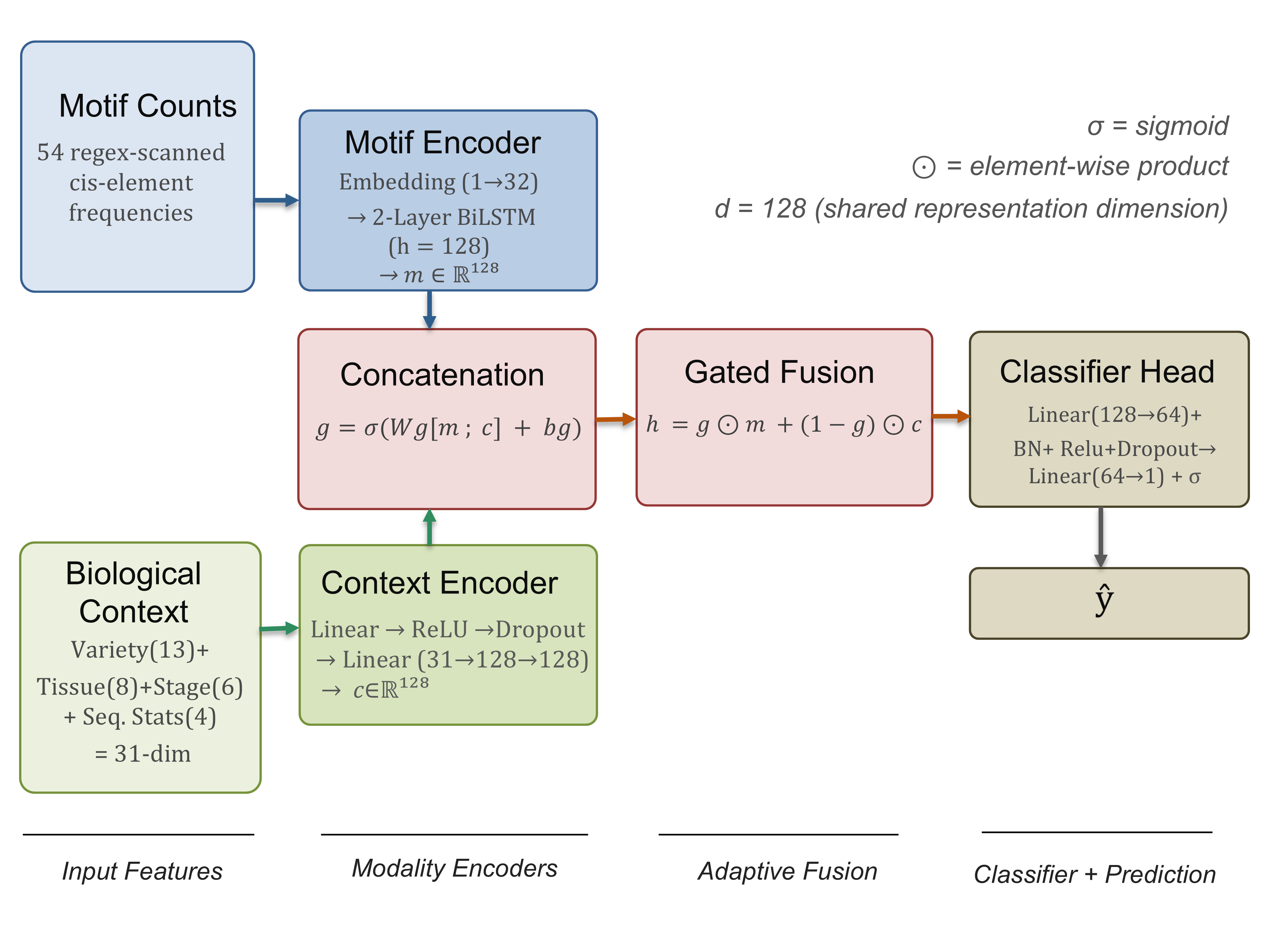}
    \caption{Schematic of the \texttt{GatedFusion} architecture (placeholder), showing the motif and context encoders feeding into the sigmoid gate of Eq.~\ref{eq:gate}.
    }
   
    \label{fig:gated_fusion}
\end{figure}

\texttt{GatedFusion} extends the shared motif-context-fusion framework with a learned gating mechanism, described below, in place of fixed concatenation.
As shown in Fig~\ref{fig:gated_fusion}, the architecture is built from three components.
\textbf{Motif encoder.} Each of the 54 motif counts is independently projected into a 32-dimensional embedding, producing a sequence of 54 tokens.
A 2-layer bidirectional LSTM~\cite{BiLSTM,schuster1997bidirectional} then processes this token sequence, allowing each position's representation to incorporate information from both preceding and following motifs in the sequence.
Forward and backward terminal hidden states are concatenated and linearly projected to produce the motif representation $\mathbf{m} \in \mathbb{R}^d$, where $d = 128$ is the shared representation dimension used throughout the fusion stage.
\textbf{Context encoder.} Separate learned embedding layers map the variety, tissue, and stage one-hot vectors into dense representations.
These are then concatenated with the four sequence statistics to produce the biological context representation $\mathbf{c} \in \mathbb{R}^d$.
\textbf{Sigmoid gate.} A learned sigmoid gate $\mathbf{g} = \sigma(W_g [\mathbf{m}; \mathbf{c}] + b_g)$ generates a per-dimension interpolation weight where $W_g$ and $b_g$ are learned weight and bias parameters, and $[\mathbf{m}; \mathbf{c}]$ denotes vector concatenation.
The fused representation is:
\begin{equation}
  \mathbf{h} = \mathbf{g} \odot \mathbf{m} + (1 - \mathbf{g}) \odot \mathbf{c}
  \label{eq:gate}
\end{equation}
where $\odot$ represents element-wise multiplication.
Because $\mathbf{g}$ is computed from the input, the model learns, for each sample, how much weight to give the motif profile ($\mathbf{m}$) versus the biological context ($\mathbf{c}$).
$\mathbf{h}$ is then passed through a feedforward classification head (hidden dim 128, Batch Normalization, dropout 0.4, sigmoid output) to predict regulation.

\section{Methodology}
\label{sec:methodology}

Training and evaluation of all seven architectures requires explicit handling of the dual imbalance in the data and a consistent experimental framework for model selection and performance reporting.

\subsection{HierarchicalFocalLoss}
\label{sec:loss}

The dataset presents two overlapping forms of imbalance: a moderate skew between up- and down-regulated labels, and a severe skew in the distribution of biological conditions, particularly rice variety.
We design a \texttt{HierarchicalFocalLoss} to address both simultaneously:
\begin{equation}
  \mathcal{L} = -\beta_t \cdot (1-q_t)^{\gamma} \cdot w_{\text{cond}} \cdot \log(q_t)
  \label{eq:loss}
\end{equation}
where $q_t$ denotes the predicted probability for the true class, $\beta_t$ is a class-balancing coefficient, $(1-q_t)^{\gamma}$ denotes the focal modulation term, and $w_{\text{cond}}$ is a condition-aware weight.
Each component addresses a distinct aspect of the imbalance.
$\beta_t$ ($\beta{=}0.467$, derived from training-set label frequencies) adjusts the relative weight assigned to each class.
The focal term~\cite{lin2017} with $\gamma{=}2.0$ down-weights confidently classified examples, concentrating learning capacity on difficult cases.
$w_{\text{cond}}$ aggregates condition-specific inverse-frequency weights for variety, tissue, and stage via geometric mean.
A scaling factor $\lambda{=}0.3$ blends this term into the loss, elevating the influence of samples from underrepresented varieties, tissues, and stages.

\subsection{Experimental Design and Validation Framework}

All models are optimized using AdamW (with learning rate set to  $3{\times}10^{-4}$ and weight decay set to $0.01$), batch size was kept 128; cosine annealing is used accompanied by  warm restarts ($T_0 = 10$, $T_{\text{mult}} = 2$), together with  gradient clipping (max norm 1.0).
Early stopping is monitored through  validation AUC using  patience of 25 epochs and a ceiling of 150 epochs.
Hidden dimension is 128 throughout; dropout is 0.4 in all models.
All experiments were conducted  on an NVIDIA GPU having CUDA support.
Final model selection uses the validation set exclusively; all reported numbers reflect held-out test set performance.
For model evaluation,  ROC-AUC serves as the primary metric; in addition,  PR-AUC, F1, Matthews Correlation Coefficient (MCC), and Balanced Accuracy were also used.
MCC is particularly informative given the simultaneous class and condition imbalance in the dataset~\cite{Chicco2020MCC}.
We additionally conduct a top-$k$ variety selection experiment, training each architecture on progressively larger variety subsets ($k = 1 \to 13$, adding varieties in descending order of sample count) to map the relationship between diversity in variety composition and predictive performance.

To evaluate whether the model genuinely uses biological context, we identify test promoters appearing under more than one (variety, tissue, stage) combination.
Because these repeated rows share the exact same promoter sequence, every motif count and sequence statistic is identical across them; only the biological context differs.
Any change in a model's prediction between two such rows can therefore only come from the biological context input.
We measure, for each model, a correct-flip rate (the fraction of variable-label promoters predicted correctly in every one of their contexts) and a spurious-flip rate (the fraction of constant-label promoters that the model wrongly flips).
Their difference $\Delta = \text{correct} - \text{spurious}$ summarizes how well a model distinguishes real context-driven changes from noise; a larger $\Delta$ is better.

\section{Experimental Results}
\label{sec:experimental}

\begin{figure*}[!t]
    \centering
    \includegraphics[width=0.8\textwidth]{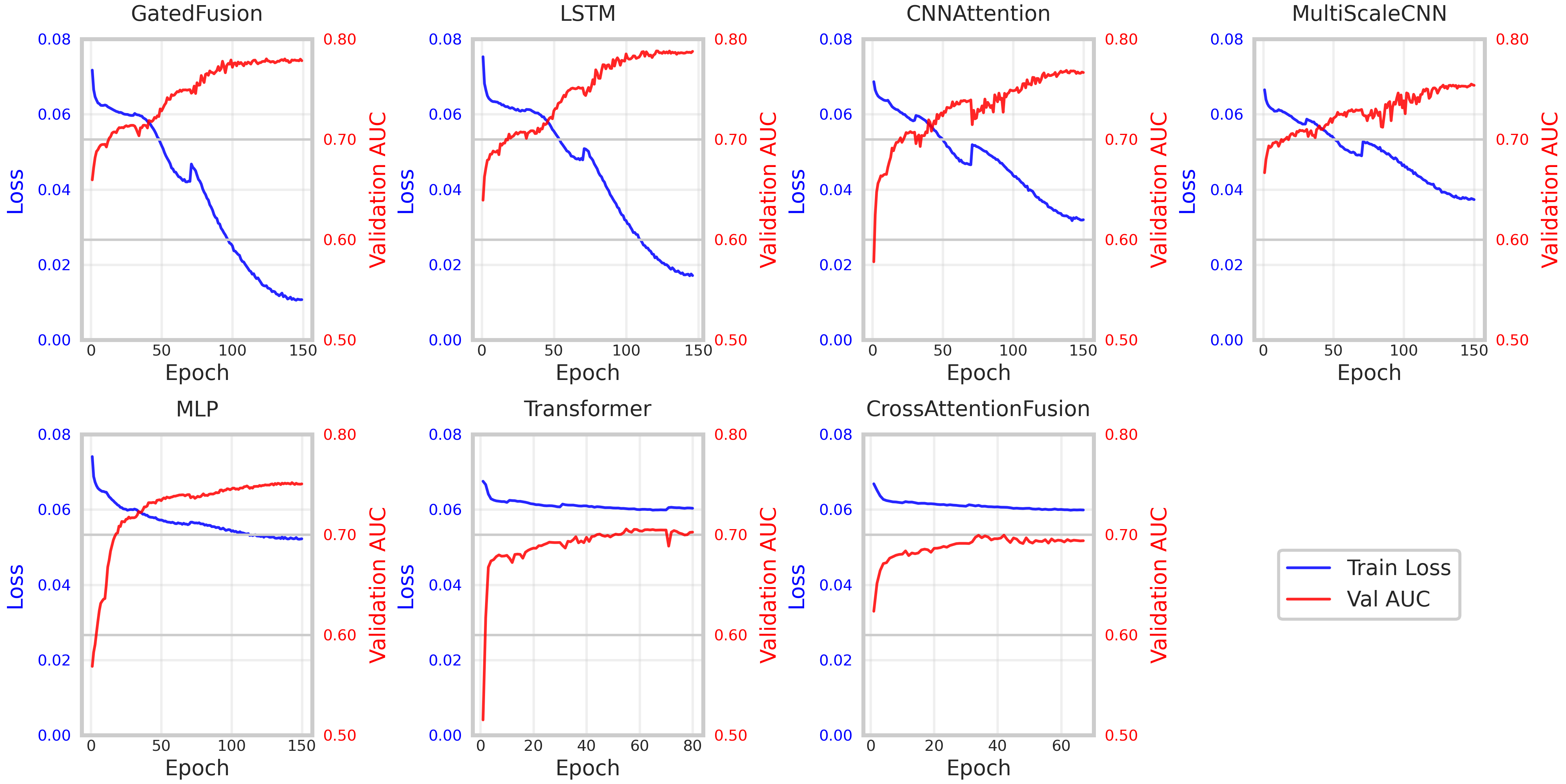}
    \caption{Training loss (blue) and validation AUC (red) over 150 epochs for all seven model architectures.
    Note that vertical axis scales differ across subplots.
    }
    
    \label{fig:training_history}
\end{figure*}

\subsection{Training Behavior}
Fig.~\ref{fig:training_history} shows training loss and validation AUC over 150 epochs for all seven architectures.
\texttt{GatedFusion} and HybridLSTM both converge smoothly, reaching peak validation AUC near epoch 120--130.
HybridCNNAttention and HybridMultiScaleCNN improve more slowly but remain stable throughout training.
HybridTransformer and CrossAttentionFusion plateau at lower AUC values and trigger early stopping at epochs 80 and 67 respectively.
HybridMLP trains for the full 150 epochs without early stopping, reaching its best validation AUC (${\approx}0.752$) only at epoch 143.

\begin{table*}[!t]
\centering
\begin{threeparttable}
\caption{Classification Performance Comparison of Seven Hybrid Models on the Test Set}
\label{tab:classification_performance}
\renewcommand{\arraystretch}{1.2}
\begin{tabular}{clcccccccc}
\hline
\textbf{Rank} & \textbf{Model} & \textbf{Acc} & \textbf{Balanced Acc} & \textbf{Precision} & \textbf{Recall} & \textbf{F1} & \textbf{ROC-AUC} & \textbf{PR-AUC} & \textbf{MCC} \\
\hline
1 & \texttt{GatedFusion}     & \textbf{0.7115} & \textbf{0.7109} & 0.7335 & 0.7205 & \textbf{0.7269} & \textbf{0.7815} & \textbf{0.8029} & \textbf{0.4213} \\
2 & HybridLSTM            & 0.7064 & 0.7057 & 0.7286 & 0.7154 & 0.7220 & 0.7795 & 0.7954 & 0.4110 \\
3 & HybridCNNAttention    & 0.6877 & 0.6847 & 0.6978 & \textbf{0.7302} & 0.7136 & 0.7633 & 0.7923 & 0.3711 \\
4 & HybridMultiScaleCNN   & 0.6819 & 0.6880 & \textbf{0.7562} & 0.5949 & 0.6659 & 0.7613 & 0.7995 & 0.3802 \\
5 & HybridMLP             & 0.6711 & 0.6780 & 0.7506 & 0.5734 & 0.6501 & 0.7498 & 0.7891 & 0.3615 \\
6 & HybridTransformer     & 0.6470 & 0.6527 & 0.7125 & 0.5662 & 0.6310 & 0.7082 & 0.7523 & 0.3085 \\
7 & CrossAttentionFusion  & 0.6288 & 0.6298 & 0.6636 & 0.6155 & 0.6387 & 0.6919 & 0.7392 & 0.2590 \\
\hline
\multicolumn{2}{l}{\textbf{Best}} & \textbf{0.7115} & \textbf{0.7109} & \textbf{0.7562} & \textbf{0.7302} & \textbf{0.7269} & \textbf{0.7815} & \textbf{0.8029} & \textbf{0.4213} \\
\hline
\end{tabular}
\end{threeparttable}
\end{table*}

\begin{figure}[!t]
    \centering
    \includegraphics[width=\columnwidth
    ]{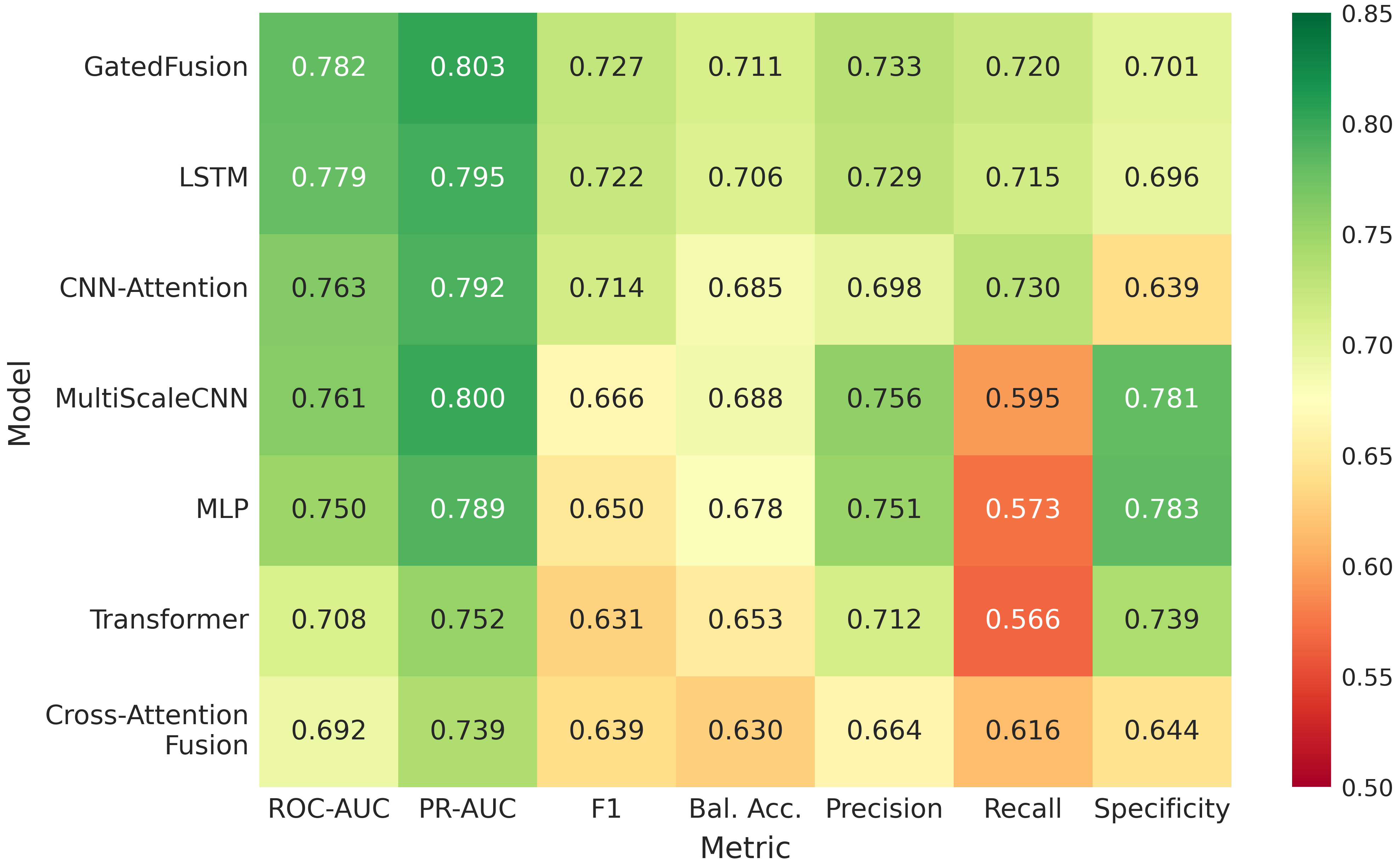}
    \caption{Test-set performance metrics heatmap for the seven hybrid models (seed~42), covering ROC-AUC, PR-AUC, F1, Balanced Accuracy, Precision,
    Recall, and Specificity. MCC is excluded so all columns share a single 0.5--0.85 colour scale; darker green indicates higher performance.
    \texttt{GatedFusion} and HybridLSTM lead across most metrics, while CrossAttentionFusion trails throughout.
    }
    \label{fig:metrics_heatmap}
\end{figure}

\subsection{Performance}

Table~\ref{tab:classification_performance} reports full test-set results for all seven models, ranked by ROC-AUC.
\texttt{GatedFusion} leads on ROC-AUC (0.7815), PR-AUC (0.8029), MCC (0.4213), and Balanced Accuracy (0.7109); HybridMultiScaleCNN edges it on Precision (0.7562) and HybridCNNAttention on Recall (0.7302).
\texttt{GatedFusion} leads on most metrics, including MCC, which best reflects the class- and condition-imbalanced dataset.
The performance separation between \texttt{GatedFusion} and HybridLSTM is modest ($\Delta$ROC-AUC = 0.0020).
This suggests that the sigmoid gate delivers a consistent, broad-based advantage rather than a narrow one.
CrossAttentionFusion occupies last place, with HybridTransformer -- despite holding the second-highest parameter count (614{,}785) -- close behind; both are examined further in Section~\ref{sec:discussion}.

Fig.~\ref{fig:metrics_heatmap} visualizes these same test-set results as a heatmap across seven metrics. MCC is omitted so all columns share a single 0.5--0.85 colour scale. \texttt{GatedFusion} has the darkest-green, highest-scoring cell in four of the seven columns: ROC-AUC, PR-AUC, F1, and Balanced Accuracy.
HybridMultiScaleCNN, HybridCNNAttention, and HybridMLP each lead on one remaining column: Precision, Recall, and Specificity, respectively. This pattern reflects the precision-recall trade-offs noted above. CrossAttentionFusion has the reddest, lowest-scoring cell on four of the seven metrics, confirming it as the weakest architecture overall. HybridTransformer still scores lower on F1 and Recall.

\begin{figure}[!t]
    \centering
    \includegraphics[width=\linewidth]{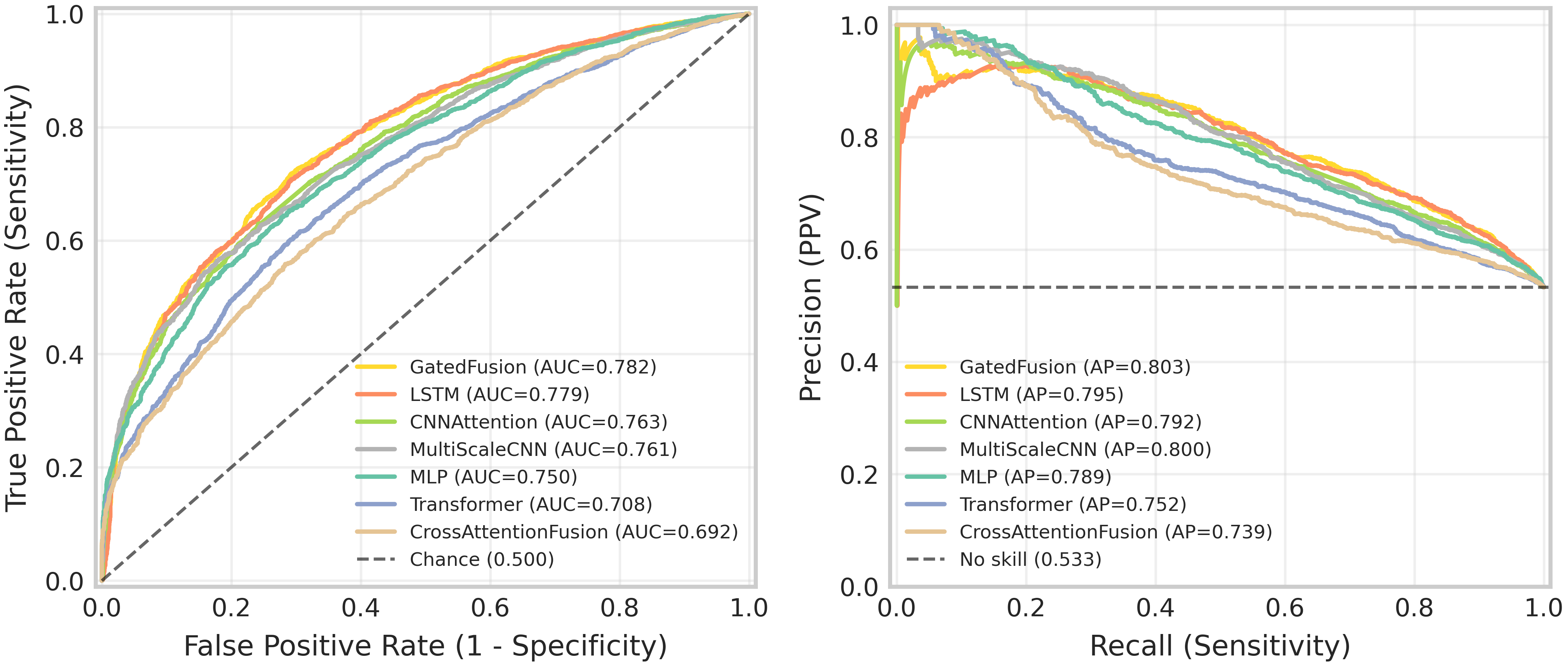}
    \caption{Discrimination performance of the seven hybrid models on the held-out test set (seed~42).
    \textbf{Left:} ROC curves, with the diagonal dashed line  marking a random classifier (AUC = 0.5).
    \textbf{Right:} precision--recall curves, with the dashed line marking the no-skill baseline ($ = 0.533$).
    Legends report each model's AUC and average precision (AP); GatedFusion performs best on both.
    } 
  \label{fig:roc_pr_panels}
    
\end{figure}

\subsection{ROC and Precision-Recall Analysis}
The left panel of Fig.~\ref{fig:roc_pr_panels} shows ROC curves for all seven models on the held-out test set.
\texttt{GatedFusion} and HybridLSTM traces are nearly coinciding with both lying substantially above all baselines.

Even the lowest-performing model (CrossAttentionFusion, AUC = 0.6919) clears the random baseline by a substantial margin, confirming that promoter motif counts encode meaningful regulatory signal independent of architectural choice.
Notably, HybridMLP achieves AUC = 0.7498 despite its architectural simplicity, further underscoring the informativeness of the motif feature representation itself.

\begin{figure*}[!t]
    \centering
    \includegraphics[width=0.8\textwidth]{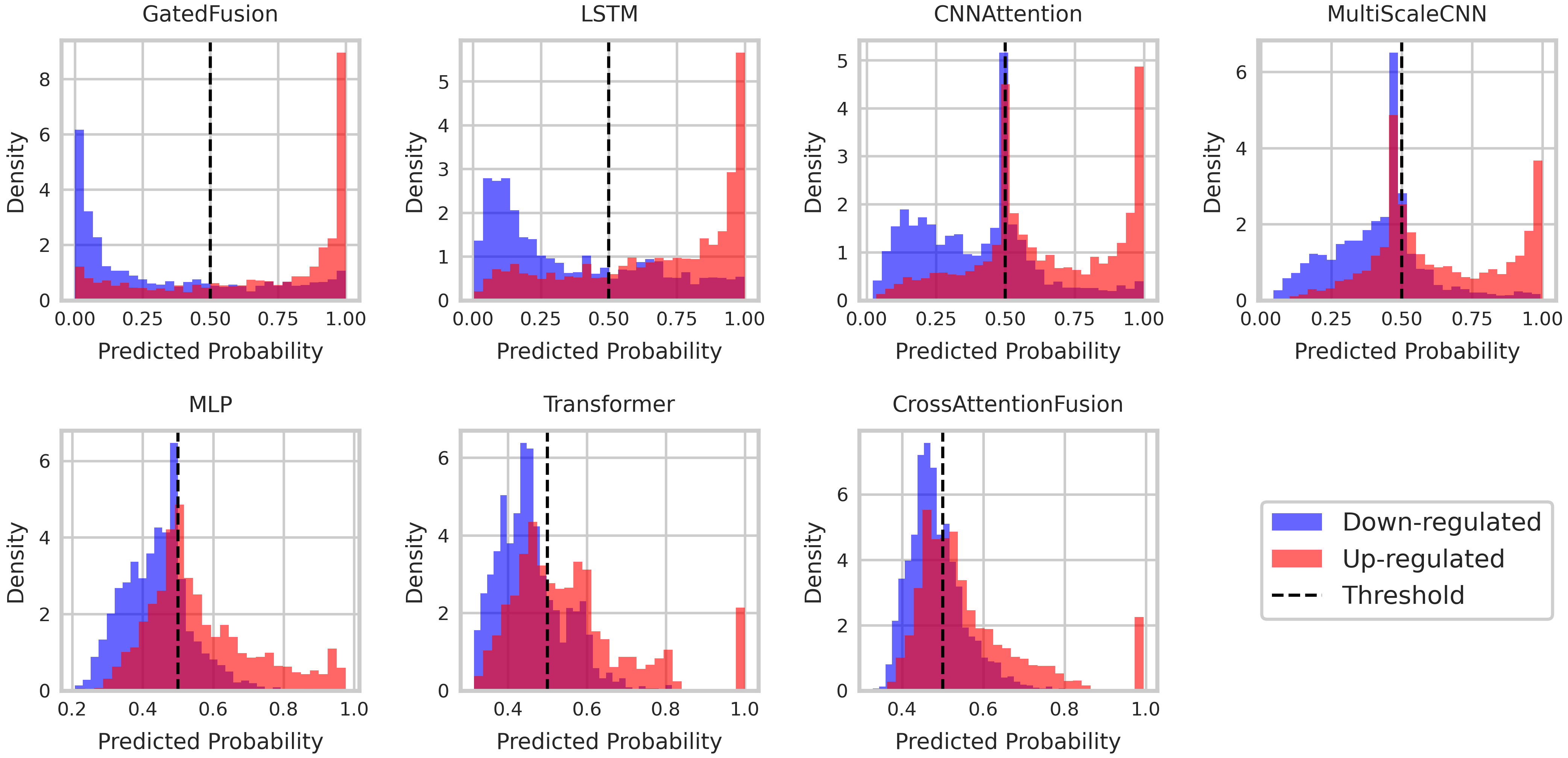}
    \caption{Prediction score distributions for down-regulated (blue) and 
    up-regulated (red) samples. Better models show greater separation between 
    the two distributions.}
    \label{fig:prediction_distributions}
\end{figure*}

 The right panel of Fig.~\ref{fig:roc_pr_panels}
 presents Precision-Recall curves.
All seven models substantially exceed the 0.533 precision baseline of a majority-class (up-regulated) classifier.
\texttt{GatedFusion} and HybridLSTM sustain precision above 0.70 at moderate recall levels, with \texttt{GatedFusion} holding the higher precision value throughout the recall range.
HybridTransformer and CrossAttentionFusion produce the lowest PR-AUC values, consistent with the heavily overlapping predicted probability distributions visible in Fig.~\ref{fig:prediction_distributions}.

\begin{table}[!t]
\centering
\caption{Confusion Matrix Summary for All Seven Models on the Test Set}
\label{tab:confusion}
\renewcommand{\arraystretch}{1.2}
\begin{tabular}{lcccc}
\hline
\textbf{Model} & \textbf{TP} & \textbf{TN} & \textbf{FP} & \textbf{FN} \\
\hline
\texttt{GatedFusion}  & \cellcolor{blue!95}\color{white}1709  & \cellcolor{blue!49}\color{white}1458  & \cellcolor{red!61}\color{white}621   & \cellcolor{red!15}663  \\
HybridLSTM            & \cellcolor{blue!92}\color{white}1697  & \cellcolor{blue!46}\color{white}1447  & \cellcolor{red!64}\color{white}632   & \cellcolor{red!18}675  \\
HybridCNNAttention    & \cellcolor{blue!100}\color{white}1732 & \cellcolor{blue!10}1329               & \cellcolor{red!100}\color{white}750  & \cellcolor{red!10}640  \\
HybridMultiScaleCNN   & \cellcolor{blue!26}1411               & \cellcolor{blue!99}\color{white}1624  & \cellcolor{red!11}455               & \cellcolor{red!84}\color{white}961  \\
HybridMLP             & \cellcolor{blue!14}1360               & \cellcolor{blue!100}\color{white}1627 & \cellcolor{red!10}452               & \cellcolor{red!96}\color{white}1012 \\
HybridTransformer     & \cellcolor{blue!10}1343               & \cellcolor{blue!73}\color{white}1537  & \cellcolor{red!37}542               & \cellcolor{red!100}\color{white}1029 \\
CrossAttentionFusion  & \cellcolor{blue!37}1460               & \cellcolor{blue!13}1339               & \cellcolor{red!97}\color{white}740   & \cellcolor{red!73}\color{white}912  \\
\hline
\end{tabular}
\end{table}

\subsection{Confusion Matrix and Score Distribution Analysis}
Table~\ref{tab:confusion} shows confusion matrices for every model on the held-out test set.
\texttt{GatedFusion} achieves the highest overall accuracy (71.2\%), correctly classifying 1{,}709 of 2{,}372 up-regulated and 1{,}458 of 2{,}079 down-regulated test samples.
Relative to HybridLSTM (70.6\%), \texttt{GatedFusion} produces fewer false negatives on the down-regulated class, which is the primary driver of its superior MCC.

HybridMultiScaleCNN and HybridMLP both skew toward high specificity at the expense of recall, reflecting the pull of the majority class in the absence of adaptive fusion.
Fig.~\ref{fig:prediction_distributions} displays the predicted probability distributions for each class.
\texttt{GatedFusion} and HybridLSTM yield well-separated bimodal distributions, with down-regulated predictions massing near zero and up-regulated predictions near one.
\texttt{GatedFusion} shows a lower density of ambiguous mid-range predictions relative to HybridLSTM, consistent with its precision advantage.
CrossAttentionFusion and HybridTransformer distribute much of their probability mass in the 0.4--0.6 range, consistent with their lower discriminative performance.

\begin{table}[!t]
\centering
\begin{threeparttable}
\caption{Per-Variety Sample Distribution and ROC-AUC for Top-3 Models}
\label{tab:cross_variety_performance}
\renewcommand{\arraystretch}{1.2}
\begin{tabular}{lrcccc}
\hline
\textbf{Variety} & \textbf{Samples (\%)} & \textbf{LSTM} & \textbf{\texttt{Gated}} & \textbf{CNN} \\
\hline
IR64        & 17,618 (39.6) & 0.7450          & \textbf{0.7461} & 0.7391          \\
N22         & 12,597 (28.3) & 0.7736          & \textbf{0.7767} & 0.7403          \\
Dhaggadeshi &  3,176 (7.1)  & 0.8478          & \textbf{0.8645} & 0.8064          \\
Nipponbare  &  2,622 (5.9)  & 0.8518          & \textbf{0.8533} & 0.7914          \\
Moroberekan &  1,879 (4.2)  & 0.6874          & \textbf{0.6946} & 0.6266          \\
IR20        &  1,769 (4.0)  & 0.8573          & 0.8799          & \textbf{0.8939} \\
IRAT109     &    956 (2.1)  & \textbf{0.7641} & 0.7619          & 0.7434          \\
Bala        &    923 (2.1)  & 0.6328          & \textbf{0.7354} & 0.6344          \\
ZS97        &    910 (2.0)  & 0.8336          & 0.7992          & \textbf{0.8340} \\
Tampha      &    719 (1.6)  & 0.7659          & \textbf{0.7768} & 0.7589          \\
Pokkali     &    624 (1.4)  & \textbf{0.8930} & 0.8543          & 0.8868          \\
Azucena     &    581 (1.3)  & \textbf{0.7384} & 0.6898          & 0.7199          \\
Chandan     &    128 (0.3)  & \textbf{0.5636} & 0.3818          & \textbf{0.5636} \\
\hline
\textbf{Mean} & & \textbf{0.7657} & 0.7550 & 0.7491 \\
\textbf{Std}  & & 0.0917          & \textbf{0.1233} & 0.0944 \\

\hline
\end{tabular}
\begin{tablenotes}
    \small
    \item Bold: best ROC-AUC across all seven models for that variety. Varieties sorted by descending sample count. LSTM = HybridLSTM; Gated = \texttt{GatedFusion}; CNN = HybridCNNAttention.
\end{tablenotes}
\end{threeparttable}
\end{table}

\subsection{Per-Variety Performance}
\label{sec:variety}

Table~\ref{tab:cross_variety_performance} reports per-variety ROC-AUC for the top-3 models alongside sample counts; bold values indicate the best score across all seven models for that variety.

\texttt{GatedFusion} achieves the best per-variety score (among these three models) on 7 of 13 varieties, HybridLSTM on 3, and HybridCNNAttention on 2, with the two tied on the remaining variety (Chandan).
On the three most data-rich varieties (IR64, N22, Dhaggadeshi), \texttt{GatedFusion} now leads outright, ahead of HybridLSTM by up to 0.0167 AUC (on Dhaggadeshi).
\texttt{GatedFusion} performs particularly well on Dhaggadeshi (0.8645), Nipponbare (0.8533), N22 (0.7767), Tampha (0.7768), and Bala (0.7354).
The higher standard deviation of \texttt{GatedFusion} scores across varieties (0.1233 vs.\ HybridLSTM's 0.0917) suggests that the gating mechanism is more sensitive to variety-level data scarcity, a pattern visible in the sample count column.

\begin{table}[!t]
\caption{Top-$k$ Variety Selection Results: Best Model Performance per Variety Subset}
\label{tab:topk_variety_selection}
\centering
\renewcommand{\arraystretch}{1.2}
\resizebox{\columnwidth}{!}{%
\begin{tabular}{clclccc}
\hline
\textbf{Rank} & \textbf{Top-K} & \textbf{Model} & \textbf{Samples} & \textbf{AUC} & \textbf{F1} & \textbf{MCC} \\
\hline
1  & Top-13 & HybridGatedFusion  & 44,502 & \textbf{0.7958} & \textbf{0.7458} & \textbf{0.4527} \\
2  & Top-9  & HybridGatedFusion  & 42,450 & 0.7895          & 0.7379          & 0.4350          \\
3  & Top-11 & HybridLSTM         & 43,793 & 0.7861          & 0.7320          & 0.4316          \\
4  & Top-10 & HybridGatedFusion  & 43,169 & 0.7848          & 0.7286          & 0.4163          \\
5  & Top-6  & HybridLSTM         & 39,661 & 0.7836          & 0.7267          & 0.4052          \\
6  & Top-12 & HybridLSTM         & 44,374 & 0.7836          & 0.7328          & 0.4198          \\
7  & Top-8  & HybridGatedFusion  & 41,540 & 0.7802          & 0.7308          & 0.4142          \\
8  & Top-7  & HybridGatedFusion  & 40,617 & 0.7785          & 0.7257          & 0.4232          \\
9  & Top-4  & HybridGatedFusion  & 36,013 & 0.7458          & 0.7102          & 0.3460          \\
10 & Top-5  & HybridLSTM         & 37,892 & 0.7452          & 0.6937          & 0.3537          \\
11 & Top-3  & HybridLSTM         & 33,391 & 0.7374          & 0.7056          & 0.3471          \\
12 & Top-2  & HybridMLP          & 30,215 & 0.7119          & 0.6328          & 0.2840          \\
13 & Top-1  & HybridMLP          & 17,618 & 0.7081          & 0.6524          & 0.2808          \\
\hline
\multicolumn{3}{l}{\textbf{Best (Top-13, HybridGatedFusion)}} & \textbf{44,502} & \textbf{0.7958} & \textbf{0.7458} & \textbf{0.4527} \\
\hline
\end{tabular}%
}
\vspace{3pt}
\parbox{\columnwidth}{\footnotesize
  Top-$K$: number of rice varieties included by descending sample size.
}
\end{table}

\begin{figure}[!t]
    \centering
    \includegraphics[width=\columnwidth]{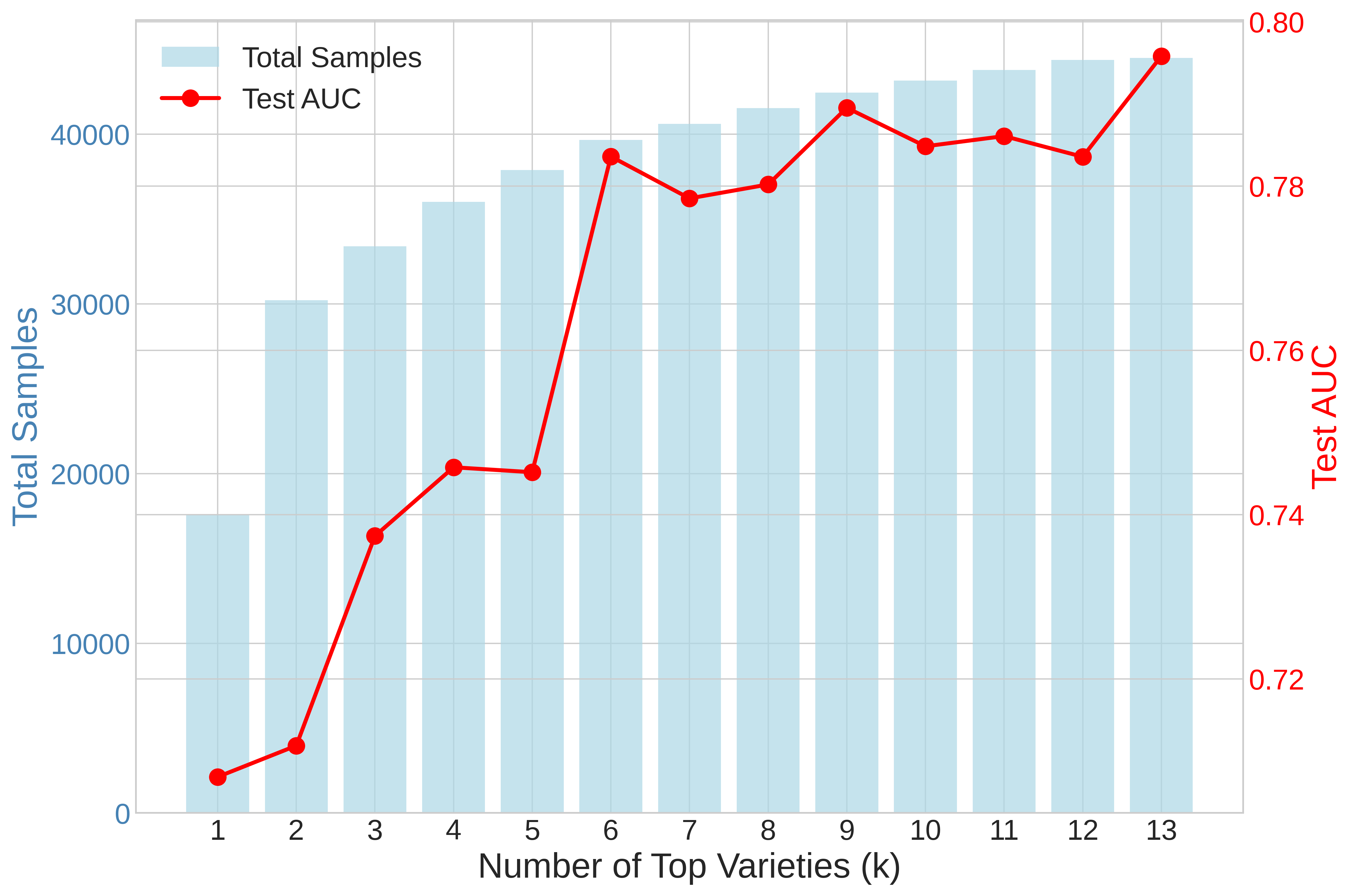}
     \caption{Relationship between the number of included rice varieties ($K$) and model performance (Test AUC, red line). The blue bars show total sample counts. Each point plots the best-performing architecture at that $K$, not a single fixed model; the winning architecture changes across $K$ (Table~\ref{tab:topk_variety_selection}). Performance improves steeply from $K$=1 to $K$=6, then fluctuates before peaking at $K$=13 (AUC = 0.7958).}
    \label{fig:topk}
\end{figure}

\subsection{Top-$k$ Variety Selection}
\label{sec:topk-variety}

Table~\ref{tab:topk_variety_selection} and Fig.~\ref{fig:topk} trace how test AUC evolves as varieties are added one by one in descending order of sample count (Table~\ref{tab:cross_variety_performance}).
The sequence begins with IR64 alone at $k = 1$, adding N22 at $k = 2$, and continuing through all 13 varieties at $k = 13$.
Three patterns emerge.
First, AUC rises from 0.7081 at $k = 1$ to 0.7958 at $k = 13$, a gain of 0.0877.
The climb is not perfectly monotonic: small dips occur at $k = 5$, $k = 7$, $k = 10$, and $k = 12$ relative to the previous step, and the largest single jump happens between $k = 5$ and $k = 6$. This jump coincides with the addition of IR20 at $k = 6$.Unlike every other variety in the subset, all of IR20's samples come from a single tissue and developmental stage (Seedling, Seedling Stage), giving it an unusually clean, condition-homogeneous motif-to-regulation signal.
All seven architectures improve simultaneously at this step, consistent with a data-driven rather than architecture-specific effect.

Second, $k = 13$ is the global optimum.
Adding the rarest variety, Chandan, at $k = 13$ does not depress performance under this fixed seed, in contrast to the pattern seen without seed control.
Third, the best-performing architecture shifts with $k$.
HybridMLP leads at $k \in \{1,2\}$.
HybridLSTM leads at $k \in \{3,5,6,11,12\}$.
\texttt{GatedFusion} leads at $k \in \{4,7,8,9,10,13\}$, including the global optimum.
This suggests \texttt{GatedFusion} benefits most once the dataset spans the full range of biological diversity.

\begin{figure}[!t]
    \centering
    \includegraphics[width=\columnwidth]{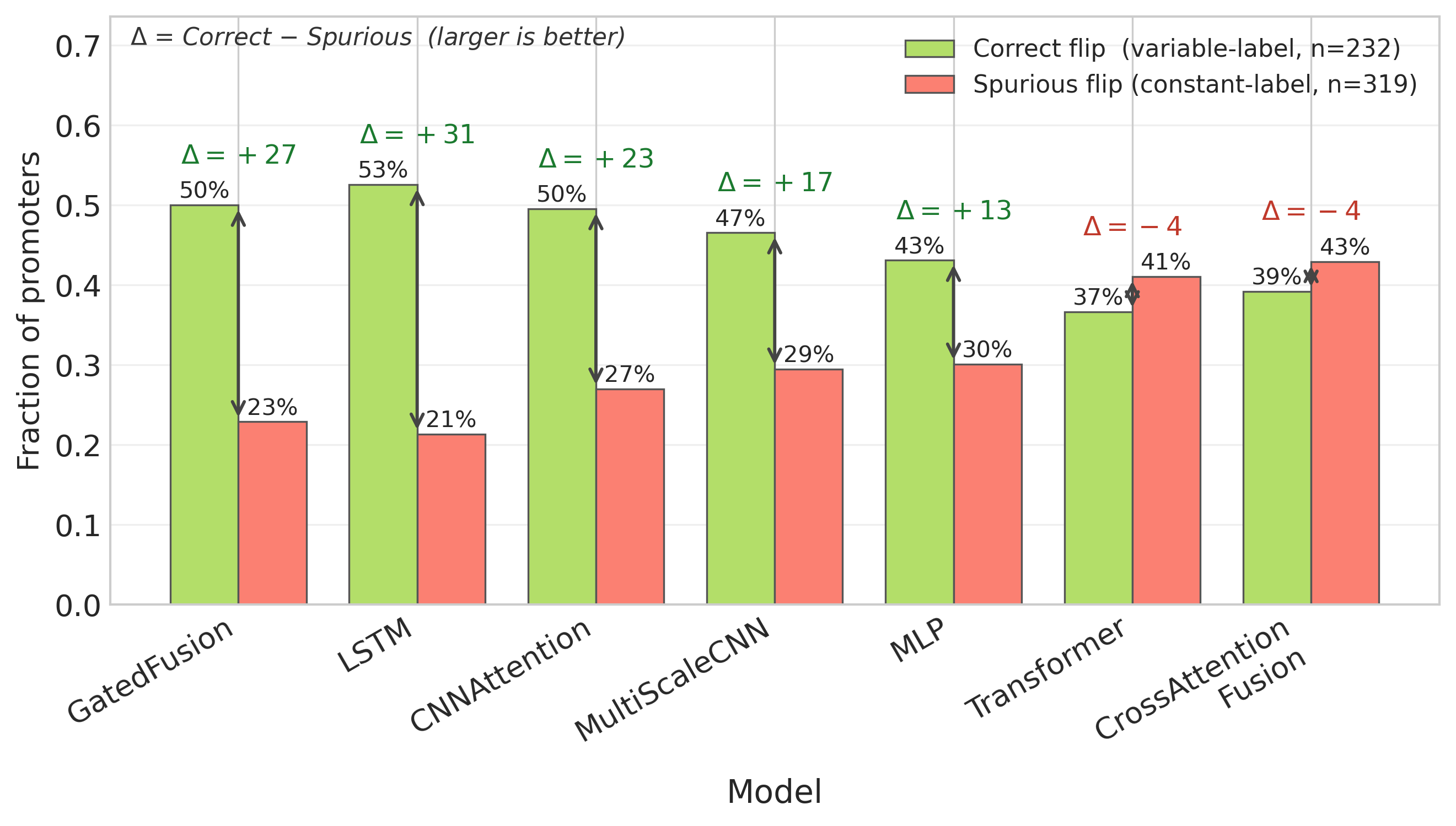}
    \caption{Does each model flip its prediction \emph{correctly} when only the
    biological context changes? Among the 551 test promoters seen under multiple
    contexts, 232 have a context-dependent true label and 319 do not.
    \textbf{Green:} fraction of the 232 predicted correctly in every context
    (correct flip; higher is better). \textbf{Red:} fraction of the 319 wrongly
    flipped (spurious flip; lower is better). $\Delta$ is their difference (larger
    is better). \texttt{GatedFusion} and HybridLSTM show the cleanest separation;
    the weakest baselines flip almost as often when they should not.}
    \label{fig:context_flip}
\end{figure}

\begin{table}[!t]
\centering
\begin{threeparttable}
\caption{Context-Flip Correctness by Model on the Test Set}
\label{tab:context_flip}
\renewcommand{\arraystretch}{1.2}
\begin{tabular}{lccc}
\hline
\textbf{Model} & \textbf{Correct flip} & \textbf{Spurious flip} & \textbf{$\Delta$} \\
               & (of 232)              & (of 319)               &      \\
\hline
\texttt{GatedFusion}  & 116 (50.0\%) & 73 (22.9\%)  & \textbf{+27} \\
HybridLSTM            & 122 (52.6\%) & 68 (21.3\%)  & \textbf{+31} \\
HybridCNNAttention    & 115 (49.6\%) & 86 (27.0\%)  & +23 \\
HybridMultiScaleCNN   & 108 (46.6\%) & 94 (29.5\%)  & +17 \\
HybridMLP             & 100 (43.1\%) & 96 (30.1\%)  & +13 \\
HybridTransformer     &  85 (36.6\%) & 131 (41.1\%) & $-4$ \\
CrossAttentionFusion  &  91 (39.2\%) & 137 (43.0\%) & $-4$ \\
\hline
\end{tabular}
\begin{tablenotes}\small
\item Correct flip: fraction of the 232 variable-label promoters (true direction
changes with context) predicted correctly in every context. Spurious flip:
fraction of the 319 constant-label promoters wrongly flipped. $\Delta =
\text{correct} - \text{spurious}$ (percentage points; larger is better).
\end{tablenotes}
\end{threeparttable}
\end{table}

\subsection{Biological Context Sensitivity}
\label{sec:context_flip}

Of the 3{,}792 distinct promoter sequences in the test set, 551 occur under two or more different biological contexts.
Among these, the true label differs across contexts for 232 (variable-label promoters, where context genuinely matters) and remains constant for 319 (constant-label promoters, where context should not change the prediction).
Fig.~\ref{fig:context_flip} and Table~\ref{tab:context_flip} report correct-flip and spurious-flip rates for all seven models.
\texttt{GatedFusion} and HybridLSTM behave best, each flipping correctly on approximately half of the variable-label promoters (116 and 122 of 232 respectively) while wrongly flipping only about a fifth of the constant-label ones (73 and 68 of 319), giving the two largest margins ($\Delta = +27$ and $\Delta = +31$ percentage points).
HybridTransformer and CrossAttentionFusion flip wrongly more often than they flip correctly ($\Delta = -4$), indicating that their sensitivity to context is closer to noise than to genuine signal.

\section{Discussion and Limitations}
\label{sec:discussion}

\textbf{Why gating helps.}
The per-dimension sigmoid gate in \texttt{GatedFusion} (Eq.~\ref{eq:gate}) adapts the fusion weight between motif and context representations to the characteristics of each individual sample.
Inspecting the learned gate on all 44{,}502 samples (Table~\ref{tab:gate_by_variety}), the mean weight assigned to the motif representation is 0.56 (context 0.44)./
This indicates that the model leans modestly on sequence while still admitting substantial context signal.
The balance is stable across varieties with mean context weights ranging from $0.41$ to $0.47$.
Moreover, context weight shows no significant dependence on variety sample size (Spearman $\rho = 0.20$, $p = 0.51$).
This suggests the gate learns a broadly consistent motif--context trade-off rather than one tuned to per-variety data availability.

\begin{table}[!t]
\centering
\begin{threeparttable}
\caption{Learned Gate Weights by Rice Variety (\texttt{GatedFusion})}
\label{tab:gate_by_variety}
\renewcommand{\arraystretch}{1.2}
\begin{tabular}{lrcc}
\hline
\textbf{Variety} & \textbf{Samples} & \textbf{Motif wt.\ ($g$)} & \textbf{Context wt.\ ($1{-}g$)} \\
\hline
IR64 & 17,618 & 0.556 & 0.444 \\
N22 & 12,597 & 0.539 & 0.461 \\
Dhaggadeshi & 3,176 & 0.582 & 0.418 \\
Nipponbare & 2,622 & 0.557 & 0.443 \\
Moroberekan & 1,879 & 0.541 & 0.459 \\
IR20 & 1,769 & 0.586 & 0.414 \\
IRAT109 & 956 & 0.583 & 0.417 \\
Bala & 923 & 0.561 & 0.439 \\
ZS97 & 910 & 0.584 & 0.416 \\
Tampha & 719 & 0.592 & 0.408 \\
Pokkali & 624 & 0.579 & 0.421 \\
Azucena & 581 & 0.575 & 0.425 \\
Chandan & 128 & 0.526 & 0.474 \\
\hline
\textbf{All} & \textbf{44,502} & \textbf{0.556} & \textbf{0.444} \\
\hline
\end{tabular}
\begin{tablenotes}\small
\item In the fusion $\mathbf{h}=\mathbf{g}\odot\mathbf{m}+(1-\mathbf{g})\odot\mathbf{c}$, $g$ is the mean weight on the motif representation and $1{-}g$ the weight on biological context (averaged over the 128 gate dimensions and all samples of each variety). Varieties are sorted by sample count. Context weight shows no significant dependence on sample size (Spearman $\rho=0.20$, $p=0.51$).
\end{tablenotes}
\end{threeparttable}
\end{table}

\textbf{Why \texttt{GatedFusion} edges HybridLSTM on ROC-AUC.}
\texttt{GatedFusion}'s marginally higher ROC-AUC (0.7815 vs.\ 0.7795) is consistent with its broader lead across MCC, PR-AUC, and Balanced Accuracy, suggesting a genuine, if modest, architectural advantage from adaptive gating rather than calibration alone.
Both top-performing models share the BiLSTM motif encoder, suggesting that sequential modeling of motif co-occurrence is the most effective processing strategy for this feature representation regardless of fusion mechanism.

\textbf{Transformer underperformance.} HybridTransformer ranks second-to-last (ahead of only CrossAttentionFusion) despite its substantial parameter count (614{,}785).

Self-attention derives its power from meaningful positional relationships between discrete tokens in a sequence.
Neither condition holds here: the 54 motif counts have no inherent ordering, and any positional patterns the attention weights learn reflect the arbitrary indexing of motif features rather than genuine regulatory biology.
With only 35{,}601 training samples, the attention weights are additionally prone to overfitting.

\textbf{Impact of \texttt{HierarchicalFocalLoss}.} 
The focal component ($\gamma = 2.0$) reduces the weights easy examples so that training concentrates on difficult cases, while the condition-frequency weighting increases the loss contribution of samples from rare varieties and tissues.
This combination enables meaningful performance on varieties such as Bala ($N = 87$ test samples, GatedFusion AUC~ = ~0.7354) that would be effectively ignored by a standard cross-entropy objective.

\begin{table}[!t]
\centering
\begin{threeparttable}
\caption{Same Promoter, Different Context: \texttt{GatedFusion} Predictions}
\label{tab:context_examples}
\footnotesize
\setlength{\tabcolsep}{4pt}
\renewcommand{\arraystretch}{1.1}
\begin{tabular}{@{}clllcc@{}}
\hline
\textbf{Seq.} & \textbf{Variety} & \textbf{Tissue} & \textbf{Stage} & \textbf{True} & \textbf{Pred.} \\
\hline
\multirow{2}{*}{P1} & Dhaggadeshi & Seedling  & Seedling     & Up   & 1.00 (Up)   \\
                    & Moroberekan & Pistil    & Reproductive & Down & 0.00 (Down) \\
\hline
\multirow{2}{*}{P2} & IRAT109     & Flag Leaf & Reproductive & Up   & 1.00 (Up)   \\
                    & Moroberekan & Pistil    & Reproductive & Down & 0.00 (Down) \\
\hline
\end{tabular}
\begin{tablenotes}\small
\item Within each block the promoter sequence---and hence every motif and
sequence-statistic feature---is identical; only the biological context differs.
For P2, both contexts share the same stage, so the flip is driven by variety and
tissue alone.
\end{tablenotes}
\end{threeparttable}
\end{table}

\textbf{Biological context matters.}
A model that correctly uses biological context should flip its prediction on variable-label promoters to match the true direction in each context, while not flipping on constant-label promoters where the true answer never changes.
The results in Section~\ref{sec:context_flip} show that \texttt{GatedFusion} satisfies both criteria more reliably than any baseline.
Simply reacting to context is not enough; the gated design reacts to it correctly and selectively.
Table~\ref{tab:context_examples} makes the effect tangible: for a single fixed promoter sequence, changing only the biological context moves \texttt{GatedFusion}'s output from near-certain up-regulation to near-certain down-regulation, matching the true label in each case.
Biological metadata carries predictive signal beyond the promoter sequence alone, and the learned gate uses that signal in a controlled way, validating the context-conditional architecture.

\textbf{Limitations.}
The global motif counting strategy treats all positions in the 1{,}000~bp promoter window equally, discarding spatial information that may be biologically meaningful.
Elements such as the TATA box are known to be functional only within a narrow window of the transcription start site \cite{grace2004tata}.
The strong concentration of data in IR64 and N22 (68\% of all samples) limits the generalizability of learned patterns to underrepresented varieties.
The MCC ceiling of ${\sim}0.421$ further indicates that promoter motif features, while genuinely informative, capture only a portion of the regulatory logic.

Integration of epigenomic and chromatin accessibility data may provide complementary signal, while end-to-end modeling of the raw nucleotide sequence could recover positional regulatory information lost by global motif counting.

\section{Conclusions}
\label{sec:conclusions}

We presented \texttt{GatedFusion}, a bidirectional LSTM with a learned sigmoid gate for adaptive fusion of promoter motif representations and biological context embeddings, applied to drought-responsive gene regulation prediction in rice.

Benchmarked against six alternative architectures on 44{,}502 samples from 13 rice varieties, \texttt{GatedFusion} achieves the best MCC (0.4213), ROC-AUC (0.7815), and PR-AUC (0.8029) on the held-out test set.

The principal findings are as follows.
Promoter motif counts contain genuine regulatory signal: even the feedforward baseline MLP exceeds ROC-AUC = 0.74.
Adaptive gated fusion outperforms fixed concatenation on precision-sensitive metrics and provides more robust handling of condition imbalance.
Biological context, encoded as dedicated variety, tissue, and stage embeddings, carries predictive signal beyond what the promoter sequence alone provides.
In a controlled experiment holding promoter sequence fixed and varying only the biological context input, \texttt{GatedFusion} correctly adjusts its prediction on variable-label promoters while avoiding spurious flips on constant-label ones ($\Delta = +27$ percentage points).
This confirms that the learned gate uses biological metadata in a controlled and meaningful way, directly validating the context-conditional architecture.
Transformer architectures are poorly matched to this low-dimensional tabular feature space and underperform simpler recurrent models.
The optimal training configuration uses all 13 available rice varieties; including the rarest variety (Chandan, $N{=}128$) improves rather than reduces performance under a fixed random seed.

Productive future directions include motif positional encoding, end-to-end sequence modeling with pre-trained genomic language models~\cite{dalla2025nucleotide,Zhou2023DNABERT2EF}, explicit modeling of variety-tissue-stage interaction effects, and generative synthesis of drought-resilient promoter sequences conditioned on a target biological context. We also plan to use transfer learning \cite{collier2018cactusnets} to make the framework applicable across a wider range of agronomic problems.

\bibliographystyle{IEEEtran}

\bibliography{references}

\end{document}